\documentclass[table]{article}

\usepackage{arxiv}

\usepackage{amsmath}

\usepackage[utf8]{inputenc} 
\usepackage[T1]{fontenc}    
\usepackage{hyperref}       
\usepackage{url}            
\usepackage{booktabs}       
\usepackage{amsfonts}       
\usepackage{nicefrac}       
\usepackage{microtype}      
\usepackage{cleveref}       
\usepackage{graphicx}
\usepackage[numbers, square, sort&compress]{natbib} 
\usepackage{doi} 

\usepackage{tikz}
\usetikzlibrary{fadings}
\usepackage{tcolorbox}
\usepackage{mathtools}
\usepackage{amsthm}
\usepackage{bbm}
\usepackage{bm}
\usepackage{tabularx}
\usepackage{threeparttable}
\usepackage{makecell}
\usepackage{multirow}
\usepackage{booktabs}
\usepackage{subcaption}
\usepackage{flushend}
\usepackage{dirtytalk}
\usepackage{xcolor}
\usepackage{circuitikz}
\usepackage{amsmath}
\usepackage{algorithm}
\usepackage{algorithmic}
\usepackage{enumitem}
\usepackage{hyperref}
\usepackage{listings}
\usepackage{tabularx}
\newcolumntype{Y}{>{\raggedright\arraybackslash}X}

\usetikzlibrary{arrows.meta,positioning,fit,shapes.geometric,calc}

\definecolor{ubblue}{HTML}{004E9F}   
\definecolor{ubyellow}{HTML}{FCBA00} 
\definecolor{ubgrey}{HTML}{909085}   

\title{Beyond Hallucinated References: A Benchmark of RAG and Agentic Approaches for Claim Verification}

\date{}

\usepackage{authblk}

\author[1,2,3]{%
	Manuela Bergau\thanks{\texttt{manuela.bergau@iais.fraunhofer.de}, ORCID-ID: 0009-0003-7167-8329}%
}
\author[2,3]{%
	Moritz Lange
}
\author[1,2,3]{%
	Rafet Sifa
}

\affil[1]{University of Bonn, Bonn, Germany}
\affil[2]{Lamarr-Institute for Machine Learning and Artificial Intelligence, Bonn, Germany}
\affil[3]{Fraunhofer IAIS, Sankt Augustin, Germany}

\renewcommand{\headeright}{}
\renewcommand{\undertitle}{}
\renewcommand{\shorttitle}{A Benchmark of RAG and Agentic Approaches for Claim Verification}

\hypersetup{
pdftitle={A Benchmark of RAG and Agentic Approaches for Claim Verification},
pdfsubject={cs.CL, cs.AI},
pdfauthor={Manuela Bergau, Moritz Lange, Rafet Sifa},
pdfkeywords={Citation verification, Claim verification, Retrieval-augmented generation, Agentic RAG, LLMs, benchmark},
}

\begin{document}
\maketitle
\begin{abstract}
As AI-assisted writing becomes common, checking whether cited sources truly support scientific claims is increasingly important. 
Existing tools can detect non-existent references, but they do not address claim-source mismatch when citations are real but misused. 
We benchmark citation-grounded claim verification with two settings: standard retrieval-augmented generation (RAG) and an agentic RAG variant with iterative tool-based retrieval. 
Across three datasets (FEVER, MMLongBench, and the scientific Error Detection dataset) and four LLMs, performance drops substantially with task complexity. 
Agentic retrieval is not universally better than standard RAG: with Gemma-4 31B the former is consistently better, but with Qwen3.6-35B-A3B and GPT-OSS 120B it is only better on the two more complex datasets. GPT~5.4-mini degrades except on Error Detection.
Increasing retrieval depth does not reliably improve Macro-F1 on the harder datasets, indicating that quantity of evidence alone is not the limiting factor; distinguishing retrieval quality from evidence interpretation requires oracle-evidence experiments that we leave to future work.
Overall, robust citation verification requires reliable retrieval, strict output control, and model-specific agent design.
\end{abstract}


\section{Introduction}

Reliability is becoming increasingly important as AI-generated papers and AI-assisted writing become more common in scientific publications. Researchers necessarily build on prior work, yet the scale of the literature makes it infeasible to manually check every citation and the claim attached to it.

Existing tools like GPTZero can detect whether a cited paper actually exists and are therefore useful for finding hallucinated references, as illustrated by recent hallucination cases in accepted NeurIPS 2025 papers \cite{hallucination_blog}.
However, this only addresses one part of the problem: a citation may point to a real paper while still misrepresenting its findings. Such cases are harder to detect, because the reference appears valid unless the source is examined in detail.
\cite{cobb_miscitation_2024} examined eight prominent psychology journals and found that out of 3{,}347 citations from 89 articles, only 81.2\% were accurate, 9.3\% left out important nuances and 9.5\% completely mischaracterised the cited findings.
Verifying scientific citation claims is especially difficult because they often require multiple pieces of evidence and careful, line-by-line reading of the source material rather than simple fact matching \cite{agarwal_citation_2023, pan-etal-2023-fact}.

Citation misuse can arise in several ways. Authors may cite a paper based on how another paper described it, without reading the original. Claims can also drift from their source over successive revisions, and AI-assisted drafting can insert references that fit the context but were never checked. In all these cases the reference itself exists, so tools that only check existence find nothing.

Checking such a claim means finding the part of the cited source it refers to. Whole papers can be loaded into the context of current LLMs, but this is expensive at scale and does not identify which passage supports the claim. Retrieval-augmented approaches instead select a few candidate passages, at the cost of adding complexity to the verification system.

While being part of the problem, LLMs may also help address it. Previous work \cite{zhang_detecting_2024} has already studied the out-of-the-box ability of LLMs to detect reference errors and verify scientific claims. Agentic approaches extend this idea by allowing a model to iteratively search for, retrieve, and reassess evidence through tool use instead of relying on a single fixed context \cite{chen2026apexsearcheraugmentingllmssearch}. 
This could be useful for citation verification, where extensive reasoning and strategic additional evidence retrieval may be required.

In this work, we benchmark multiple LLMs on the claim verification task using three datasets ranging from classical to scientific claims. We evaluate a standard retrieval-augmented generation (RAG) pipeline and an agentic approach across multiple LLMs under matched conditions. Our goal is to assess whether iterative, tool-based verification provides advantages over standard RAG, particularly for the more complex claims that arise in scientific writing.

We make four contributions:
\begin{enumerate}
    \item We assemble a benchmark for citation-grounded claim verification from three datasets of increasing difficulty.
    \item We compare a standard RAG pipeline and an agentic approach across four LLMs under matched conditions.
    \item We evaluate end to end, counting failures of tool use and formatting as errors.
    \item We report resource consumption and cost-normalised performance.
\end{enumerate}

\section{Related Work}

Automated claim verification has received increasing attention as manual
citation checking becomes infeasible at scale.

\cite{dmonte_claim_2025} provided a taxonomy of LLM-based claim verification,
showing how RAG and claim decomposition address limitations of traditional
pipelines while identifying hallucinations and knowledge conflicts as
persistent challenges. The survey covers open-domain claim verification where the supporting evidence needs to be located in a database or external sources, whereas in our setting the source is given and supporting evidence may or may not be within it.
\cite{zhang_detecting_2024} demonstrated that LLMs
can detect citation errors out-of-the-box without domain-specific fine-tuning, but they supply the reference abstract directly as context, so retrieval is not part of the task. We include the retrieval in our end-to-end performance evaluation.
\cite{huang_quotation_2026} studied the same task under the name `quotation error detection' and showed that LoRA fine-tuning outperforms prompt-based approaches on SciFact and NealSmith. They also report that retrieval-augmented prompting does not consistently help: on SciFact, whose annotation is derived from abstracts, adding retrieved full-text passages lowers Macro-F1 by more than ten points compared to zero-shot prompting. We evaluate models without fine-tuning and add iterative tool-based retrieval, which they list as an unexplored option.
\cite{deng_next_2025} advocated for moving beyond abstract-only verification toward full-text parsing with citation tracking and temporal filtering. Their setting still requires the evidence document to be identified within a large corpus, whereas in citation-grounded verification the source is given and only the relevant passage inside it has to be located.
\cite{semanticcite2025} presented SemanticCite, a full-text citation verification system combining hybrid dense and sparse retrieval with neural reranking and fine-tuned Qwen3 models, together with a dataset of 1,111 citations across eight disciplines annotated with a four-class scheme that adds an \emph{Uncertain} category. Their pipeline performs a single retrieval pass rather than iterative tool use, and their models are fine-tuned for the task, whereas we evaluate off-the-shelf models and vary only the retrieval paradigm.

Recent work integrates agentic frameworks for verification.
\cite{fenzna_multi-llm_2025} proposed a multi-agent system showing that streamlined agent architectures can outperform more complex designs. Instances for which no single label is returned are excluded from their scores, at rates between 1.8\% and 10.65\% depending on the configuration. We count such cases as errors instead. Furthermore, the authors vary the agent architecture while holding the underlying model fixed, whereas we hold the architecture fixed and vary the model.
\cite{tan_scitrue_2026} introduced claim decomposition linked to specific verifiable evidence in primary literature, achieving superior attribution accuracy, whereas our agent performs no claim decomposition by design, so our results give a lower bound on what agentic verification achieves without task-specific engineering.
\cite{hong_citellm_2026} presented an agentic platform that routes queries to trusted academic repositories, mitigating hallucination during scientific drafting. This approach targets reference discovery rather than verification of an existing citation.

Regarding system transparency, \cite{app132312608} highlighted a gap between local prediction justifications and global model transparency in fact-checking systems, calling for explanation-learning-friendly datasets.

Agentic retrieval has also been studied more broadly \cite{singh_agentic_2025}, for example through iterative retrieve-and-reason loops \cite{yao_react_2022, trivedi_interleaving_2023} and self-reflective retrieval \cite{asai_selfrag_2023}. We do not aim to improve on these designs, but to measure what a standard tool-use agent achieves on citation verification compared to single-pass retrieval under the same conditions.

\section{Method}

\subsection{Task Definition}
In contrast to classical fact-checking, where the source underlying a
claim is unknown, scientific writing includes an explicit citation for
each claim. However, a claim may be true in general but not supported by
the cited source. Blindly trusting citations creates a false sense of
correctness. We therefore describe our task as follows. Given a claim $c$ and its cited
source $d$, a verifier $f$ predicts a label
\begin{equation}
\hat{y} = f(c, d) \in \mathcal{Y},
\end{equation}
where the evidence supporting the decision has to be found within
$\mathcal{C}(d)$, the set of retrievable passages of $d$. In contrast to
open-domain fact-checking, $d$ is known; the difficulty lies in locating the
relevant evidence inside it and in judging the claim against that evidence
rather than against world knowledge.

\subsection{Datasets}

We performed our experiments on three datasets. To our knowledge, only one public dataset from prior work contains scientific papers paired with citation claims \cite{zhang_detecting_2024}. Therefore, for a more in-depth analysis, we created two additional datasets based on FEVER and MMLongBench.
Table~\ref{tab:label-dist} reports the label distribution of each dataset.

\begin{table}[t]
\centering
\caption{Label distributions across datasets.}
\label{tab:label-dist}
\small
\begin{tabular}{l l rr}
\toprule
\textbf{Dataset} & \textbf{Label} & \textbf{Count} & \textbf{\%} \\
\midrule
\multirow{3}{*}{FEVER}  
    & Supports         & 3{,}333 & 33.3 \\
    & Refutes          & 3{,}333 & 33.3 \\
    & Not Enough Info  & 3{,}333 & 33.3 \\
\addlinespace
\multirow{2}{*}{MMLongBench}  
    & Fully substantiate     & 80  & 48.2 \\
    & Unsubstantiate         & 86  & 51.8 \\
\addlinespace
\multirow{3}{*}{Error Detection}  
    & Fully substantiate     & 105 & 50.5 \\
    & Partially substantiate & 10  & 4.8 \\
    & Unsubstantiate         & 93  & 44.7 \\
\bottomrule
\end{tabular}
\end{table}

\paragraph{\textbf{FEVER}}
The Fact Extraction and VERification (FEVER) dataset is generated from Wikipedia sentences and is intended for retrieving the evidence needed for verification \cite{Thorne18Fever}. Claims are classified as `Supported', `Refuted', or `Not Enough Info'.
Because our setting assumes a known source citation, we constructed documents by grouping multiple evidence texts and appending a citation marker to each sentence. Each document contains a fixed set of 50 evidence texts.
We use the provided development and test splits, each containing 9,999 claims.

Grouping evidence texts into documents reproduces the retrieval setting of our task while keeping the gold evidence identifiable, and assigning a random document to `Not Enough Info' claims imitates a citation that is unrelated to the claim rather than one that misrepresents it. We therefore use FEVER as a control condition, in which the evidence is short and its presence or absence is determined by construction. It is not intended as a model of scientific citation misuse and contains no partially supported claims.

\paragraph{\textbf{MMLongBench}}
The MMLongBenchDoc dataset is intended as a benchmark for long-context document understanding \cite{mmlongbench} and consists of question-answer pairs over documents. 
We filtered it by document type (`academic\_paper') and excluded questions about document style (e.g., heading color, number of images) retaining only content-based questions. 
This resulted in 97 question-answer pairs. 
Based on these pairs, we used Qwen-Coder-Next-FP8 \cite{qwen_qwen3_coder_next_tech_report} to formulate one correct and one incorrect claim in a style resembling method-section statements. The prompts are given in \cref{claim_generation} and some examples can be found in \cref{tab:data_examples}.
All generated claims were reviewed manually by one of the authors. Claims were removed if they were nonsensical, could not be decided from the source, or did not resemble a method-section statement.
Inspired by \cite{zhang_detecting_2024}, the labels are `Fully substantiate' and `Unsubstantiate'.

\paragraph{\textbf{Scientific Error Detection}}
We use the dataset from \cite{zhang_detecting_2024}. However, we could not access all PDFs and some available PDFs were retracted versions with overlaid notices, which may introduce parsing artifacts. For 36 of 244 claims, the PDF was unavailable. As a result, our findings are not directly comparable to
\cite{zhang_detecting_2024}. A further difference is that \cite{zhang_detecting_2024}
provide the source abstract directly as context, while our models have to retrieve the evidence themselves.

The three datasets form a difficulty gradient. FEVER pairs claims from an existing fact-verification benchmark with short Wikipedia evidence: for the `Supported' and `Refuted' classes the evidence is contained in the constructed document by design, while `Not Enough Info' claims are paired with a document that does not contain it. 
MMLongBench and the Error Detection dataset both use academic papers, where the relevant evidence is spread in small parts over a long document and may appear in text, tables or figures. They differ in the origin of their claims: those in MMLongBench are generated from question-answer pairs, while the Error Detection dataset contains real citation claims.

For the two academic datasets, reliable retrieval evaluation is not easily possible. MMLongBench annotates evidence at page level and the answers are not verbatim quotes from the source. Matching an annotated answer against retrieved chunks yields neither a sound hit criterion nor a sound recall criterion. A chunk-level gold standard would require manual annotation. Error Detection provides no evidence annotation at all.
We therefore report end-to-end verification performance only, and note that evaluating retrieval on these benchmarks is itself an open problem.

\section{Experimental Setup}

\begin{figure*}[t]
    \centering
    \includegraphics[width=0.9\textwidth]{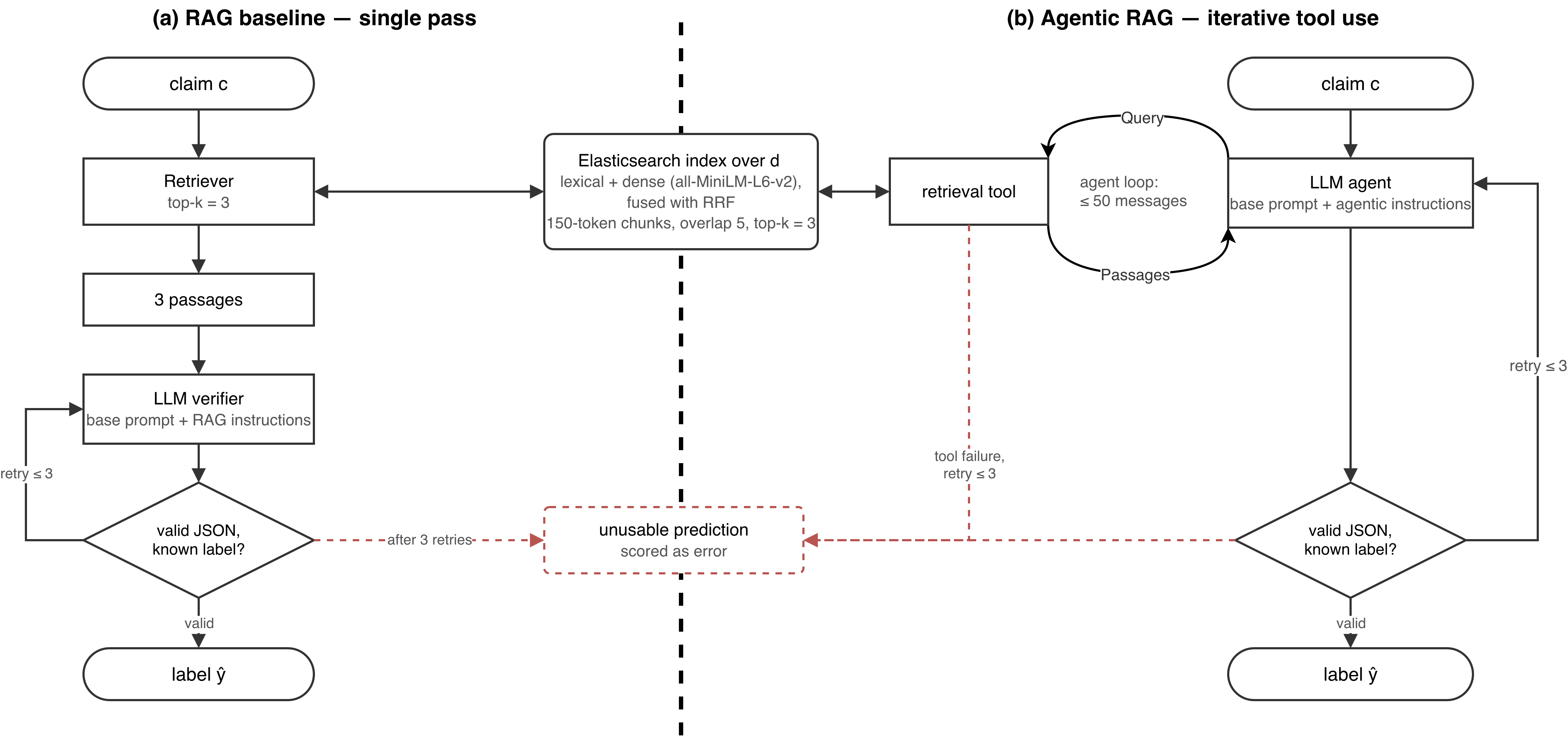}
    \caption{Illustration of the two approaches. In the RAG baseline, retrieval is done once with the claim as query, while in the agentic RAG approach the agent can formulate multiple queries.}
    \label{fig:pipeline}
\end{figure*}

We compare two retrieval-augmented generation settings, a standard RAG baseline and an agentic RAG approach, across three datasets and four LLMs. 
To isolate the effect of reasoning strategy from model choice, all
pipeline components are held constant. Models use the same base prompt template throughout, varying only in its label instructions by dataset and its retrieval instructions by setting. 
Decoding parameters (temperature, max tokens, stop criteria) are fixed per model across all conditions. 
The full prompt templates are given in \cref{prompts}. The setup is illustrated in \cref{fig:pipeline}.

The model output is parsed as JSON with a label and a reason. A prediction is counted as unusable if no output was produced within the message limit, or if the returned label is not in the label set of the dataset. Tool calls and output validation are retried up to three times. Unusable predictions are counted as errors in all reported scores.

\subsection{Models}
We evaluate four LLMs spanning different model families, architectures,
and scales: GPT-OSS 120B \cite{gptoss} (open-weight, dense), Gemma-4 31B \cite{gemma_4} (open-weight,
dense), Qwen3.6-35B-A3B \cite{qwen36_35b_a3b} (open-weight, mixture-of-experts,
35B total / 3B active parameters), and GPT~5.4-mini (closed-weight, API-based).
This selection covers open- and closed-weight models as well as dense and
sparse architectures across varying scales. GPT-OSS 120B, Gemma-4 31B, and
Qwen3.6-35B-A3B are hosted locally using
vLLM;\footnote{\url{https://github.com/vllm-project/vllm}} GPT~5.4-mini is
accessed via API. All experiments use temperature${}=0$ to ensure
reproducibility.
For GPT~5.4-mini, we select the reasoning level based on a preliminary
ablation on Error Detection (RAG; see \cref{tab:reasoning-ablation}).
We find that higher reasoning levels degrade performance as the model expands its
verification scope beyond the cited content.
Although \emph{No reasoning} performed best in the ablation, we used \emph{low} reasoning for comparability because the other evaluated models also perform non-trivial reasoning by design.

\subsection{Experiments}
Across both settings, retrieval uses hybrid Elasticsearch search (lexical + dense with Reciprocal Rank Fusion), with \texttt{sentence-transformers/all-MiniLM-L6-v2} embeddings over 150-token chunks with a minimum overlap of 5 tokens and top-$k=3$. Chunk size, overlap and retrieval depth follow common practice rather than
dataset-specific tuning; the effect of retrieval depth is reported in
\cref{topk_ablation}.

\subsubsection{RAG Baseline}
The baseline pipeline follows a conventional two-stage design. Given a
claim, the system first retrieves the top-$k$ relevant passages from the
indexed corpus, then provides the
claim and retrieved passages to an LLM, which outputs a verification
label and rationale. This baseline performs single-pass retrieval and
inference without iterative tool use.

\subsubsection{Agentic RAG}
Unlike standard RAG, the agentic system does not receive the top-$k$ relevant passages in the first prompt. Instead, the agent has access to a retrieval tool that returns passages for a given query. This allows the agent to adapt queries based on information needs and refine retrieval over multiple steps.

Our agentic setup is deliberately minimal: the agent receives a single
retrieval tool over the same index as the RAG baseline, without task-specific planning or claim decomposition. This separates the effect of iterative retrieval from that of agent design and gives a lower bound on agentic performance. Our results therefore describe this type of agent rather than agentic RAG in general.

The two settings differ in more than whether retrieval is iterative. The RAG baseline receives its passages directly, while the agent has to decide how to search, and can additionally fail through tool use or message limits. We report end-to-end scores for this reason, but the comparison does not isolate iterative retrieval alone.

\section{Results}

\subsection{Overview}

Table~\ref{tab:main-results} summarizes performance across all datasets and
settings. We highlight our key findings.

\begin{table*}
\centering
\caption{Fact verification performance (Accuracy / Macro-F1, in \%) across datasets and settings. Values after $\pm$ are the half-width of the 95\% bootstrap confidence interval for Macro-F1 (B=10{,}000, percentile method). By default, failed predictions count as wrong; scores in brackets exclude them.}
\label{tab:main-results}
\resizebox{\textwidth}{!}{%
\begin{tabular}{l cc cc cc}
\toprule
& \multicolumn{2}{c}{\textbf{FEVER}}
& \multicolumn{2}{c}{\textbf{MMLongBench}}
& \multicolumn{2}{c}{\textbf{Error Detection}} \\
\cmidrule(lr){2-3} \cmidrule(lr){4-5} \cmidrule(lr){6-7}
\textbf{Model} & RAG & Agentic & RAG & Agentic & RAG & Agentic \\
\midrule
GPT-OSS 120B & 92.8 / 92.7 $\pm$0.5 & 82.5 / 87.6 $\pm$0.6 (93.5 / 93.5) & 66.9 / 67.6 $\pm$7.3 & 63.3 / 69.1 $\pm$7.1 (71.0 / 73.5) & 46.6 / 35.6 $\pm$5.2 & 45.7 / 39.0 $\pm$6.6 (51.1 / 41.4) \\
Gemma-4 31B & 94.2 / 94.2 $\pm$0.5 & \textbf{94.7 / 94.7} $\pm$0.4 & 68.7 / 67.4 $\pm$7.4 & \textbf{73.5 / 73.0} $\pm$6.9 & 51.0 / 38.0 $\pm$6.1 & \textbf{58.2} / 44.1 $\pm$8.7 \\
Qwen3.6-35B-A3B & 94.5 / 94.5 $\pm$0.5 & 81.0 / 81.1 $\pm$0.8 (81.1 / 81.2) & 63.3 / 63.0 $\pm$7.6 & 69.3 / 71.9 $\pm$6.9 (71.0 / 72.9) & 49.0 / 36.1 $\pm$5.5 & 48.6 / 38.3 $\pm$6.0 (50.0 / 38.9) \\
GPT 5.4-mini & 92.9 / 92.9 $\pm$0.5 & 88.3 / 88.3 $\pm$0.6 & 62.7 / 63.3 $\pm$7.6 & 48.8 / 51.9 $\pm$7.8 & 43.8 / 32.5 $\pm$4.7 & 56.7 / \textbf{48.5} $\pm$6.1 \\
\bottomrule
\end{tabular}%
}
\end{table*}

\paragraph{Performance degrades with complexity}
All models exceed 92\% Macro-F1 on FEVER (RAG) but drop to 52\%--73\% F1 on MMLongBench and below 50\% F1 on Error Detection. The widening gap between Accuracy and Macro-F1 on Error Detection indicates class-collapsed predictions.
In the agentic setting, Gemma-4 31B achieves the highest Accuracy (58.2\%) on Error Detection
while GPT~5.4-mini achieves the highest Macro-F1 (48.5\%). This divergence
reflects GPT~5.4-mini's tendency to overpredict \emph{Partially substantiate}, which boosts recall on this rare class (4.8\% of instances) at the cost of overall accuracy.

\paragraph{Agentic gains are model-dependent}
Except for GPT~5.4-mini, all models improve in the agentic setting on the two more complex datasets:
GPT-OSS 120B degrades significantly on FEVER ($\Delta$F1 = -5.1 $\pm$0.6), with positive point estimates on MMLongBench (+1.5 $\pm$7.7) and Error Detection (+3.4 $\pm$6.9) that are within noise.
Qwen3.6-35B-A3B degrades significantly on FEVER ($\Delta$F1 = -13.4 $\pm$0.8), gains significantly on MMLongBench (+8.9 $\pm$6.5), and shows a non-significant point-estimate gain on Error Detection (+2.0 $\pm$7.2).
GPT-OSS 120B's degradation on FEVER is caused by failed predictions: excluding them, it reaches 93.5\% F1, slightly above its RAG result. For Qwen3.6-35B-A3B the score remains at 81.2\% F1 when failures are excluded, indicating a loss in verification quality rather than a robustness problem.
Gemma-4 31B gains +0.5 F1 on FEVER (±0.3, significant), with positive point estimates on MMLongBench (+5.6 ±6.3) and Error Detection (+5.8 ±6.6) that are within the 95\% CI of zero.
In contrast, GPT 5.4-mini degrades significantly from 92.9 to 88.3 F1 on FEVER ($\Delta$F1 = -4.6 $\pm$0.7) and from 63.3 to 51.9 on MMLongBench ($\Delta$F1 = -11.4 $\pm$7.9), suggesting that its current agent interaction pattern is less effective for these datasets.

\paragraph{Formatting and tool-use errors conflate reasoning evaluation}
GPT-OSS 120B fails to produce a prediction for $\sim$11\% of claims
in the agentic setting across all three datasets, caused by repeated
hallucination of non-existent tool names that exhaust the retry limit
(3 attempts). Qwen3.6-35B-A3B exhibits lower failure rates (2--3\% on
MMLongBench and Error Detection) due to exceeding the maximum message
limit. 
On FEVER, Qwen3.6-35B-A3B produces occasional invalid
labels at negligible rates ($<$0.05\%). Gemma-4 31B produces valid
predictions for all claims across all settings.
These failures are model-specific in kind, not only in rate: tool-name hallucination and message-limit exhaustion call for different countermeasures. A configuration tuned for one model therefore does not transfer to another.

\subsection{Resource Usage and Efficiency}

\begin{table*}[b]
\centering
\caption{Average resource usage per claim (input tokens / output tokens / tool calls). Tool calls are only applicable in the Agentic setting.}
\label{tab:efficiency-full}
\resizebox{\textwidth}{!}{%
\begin{tabular}{l l rrr rrr rrr}
\toprule
& & \multicolumn{3}{c}{\textbf{FEVER}} 
& \multicolumn{3}{c}{\textbf{MMLongBench}} 
& \multicolumn{3}{c}{\textbf{Error Detection}} \\
\cmidrule(lr){3-5} \cmidrule(lr){6-8} \cmidrule(lr){9-11}
\textbf{Model} & \textbf{Setting} & In & Out & Calls 
& In & Out & Calls & In & Out & Calls \\
\midrule
\multirow{2}{*}{GPT-OSS 120B} 
    & RAG     & 594   & 167  & --   & 599    & 307   & --   & 660    & 338   & --  \\
    & Agentic & 4{,}594 & 510 & 2.8  & 13{,}460 & 1{,}006 & 5.2  & 8{,}640 & 903   & 4.4 \\
\addlinespace
\multirow{2}{*}{Gemma-4 31B} 
    & RAG     & 593   & 62   & --   & 610    & 89    & --   & 629    & 89    & --  \\
    & Agentic & 1{,}111 & 85   & 2.1  & 4{,}548 & 207   & 3.8  & 3{,}034 & 173   & 3.2 \\
\addlinespace
\multirow{2}{*}{Qwen3.6-35B-A3B} 
    & RAG     & 571   & 953  & --   & 554    & 1{,}667 & --   & 622    & 1{,}881 & --  \\
    & Agentic & 6{,}175 & 2{,}476 & 3.1  & 45{,}479 & 6{,}470 & 6.8  & 61{,}536 & 9{,}914 & 7.8 \\
\addlinespace
\multirow{2}{*}{GPT 5.4-mini} 
    & RAG     & 531 & 91 & -- & 536 & 181 & -- & 597 & 196 & -- \\
    & Agentic & 1{,}479 & 93 & 2.3 & 1{,}317 & 115 & 2.1 & 1{,}676 & 137 & 2.3 \\
\bottomrule
\end{tabular}%
}
\end{table*}

Table~\ref{tab:efficiency-full} reports average input tokens, output tokens,
and tool calls per claim across all datasets and settings. In the RAG setting,
input token counts are comparable across models ($\sim$550--660), as they are
largely determined by the retrieval context. Output tokens, however, vary
substantially: Qwen3.6-35B-A3B produces 15--20$\times$ more output tokens than
Gemma-4 31B even in the RAG setting (e.g., 1{,}881 vs.\ 89 on Error
Detection), reflecting excessive verbosity without corresponding performance
gains.

In the agentic setting, differences amplify. Qwen3.6-35B-A3B consumes up to 61.5k
input tokens and 9.9k output tokens per claim on Error Detection---roughly
20$\times$ more than Gemma-4 31B (3.0k input, 173 output)---while achieving
substantially lower Macro-F1 (38.3 vs.\ 44.1). This is driven by a higher
number of tool calls (7.8 vs.\ 3.2), many of which appear to be redundant
or poorly targeted. GPT-OSS 120B falls between the two extremes in token
usage but, like Qwen3.6-35B-A3B, converts additional computation into only modest performance gains. Gemma-4 31B emerges as the most cost-effective model,
achieving the highest Macro-F1 on FEVER and MMLongBench with the fewest tokens and tool calls.

\begin{table}[t]
\centering
\caption{Cost-normalised performance: Macro-F1 per 1k total tokens (higher = more efficient).}
\label{tab:cost-normalised}
\small

\begin{tabular}{l l rrr}
\toprule
& & \multicolumn{3}{c}{\textbf{F1 / 1k tokens}} \\
\cmidrule(lr){3-5}
\textbf{Model} & \textbf{Setting} & FEVER & MML & ErrDet \\
\midrule
\multirow{2}{*}{GPT-OSS 120B}
    & RAG     & 121.9 & 74.6 & 35.7 \\
    & Agentic & 17.2  & 4.8  & 4.1 \\
\addlinespace
\multirow{2}{*}{Gemma-4 31B}
    & RAG     & 143.7 & \textbf{96.4} & \textbf{53.0} \\
    & Agentic & 79.1  & 15.3 & 13.8 \\
\addlinespace
\multirow{2}{*}{Qwen3.6-35B-A3B}
    & RAG     & 62.0  & 28.4 & 14.4 \\
    & Agentic & 9.4   & 1.4  & 0.5 \\
\addlinespace
\multirow{2}{*}{GPT~5.4-mini}
    & RAG     & \textbf{149.4} & 88.3 & 41.0 \\
    & Agentic & 56.2  & 36.2 & 26.8 \\
\bottomrule
\end{tabular}

\end{table}

Table~\ref{tab:cost-normalised} reports cost-normalised performance
(Macro-F1 per 1{,}000 total tokens). GPT~5.4-mini achieves the highest
efficiency on FEVER (149.4), while Gemma-4 31B dominates on MMLongBench
(96.4) and Error Detection (53.0) in the RAG setting. Across all
datasets, the agentic setting is substantially less cost-efficient than
RAG. In the agentic setting, Gemma-4 31B is most efficient on FEVER (79.1),
while GPT~5.4-mini's low token usage makes it the most efficient agentic model on MMLongBench (36.2) and Error Detection (26.8). Qwen3.6-35B-A3B is consistently the least efficient in both settings,
consuming up to 71k tokens per claim for the lowest Macro-F1 of any model.

\subsection{Model Ranking}
On Macro-F1, Gemma-4 31B performs best on FEVER (94.7\%) and MMLongBench (73.0\%) in the agentic setting, while GPT~5.4-mini achieves the highest
Macro-F1 on Error Detection (48.5\%, Agentic) (though this is partially
driven by liberal over-prediction of \emph{Partially substantiate} rather
than genuine identification of partial support). Considering overall robustness, Gemma-4 31B remains the most consistent model: it is the only one whose point estimate improves across all three datasets under the agentic setting without failed prediction attempts, though only the FEVER gain is significant and the MMLongBench and Error Detection improvements are within the 95\% CI of zero.
GPT-OSS 120B is competitive in RAG but systematically fails to produce predictions in the agentic setting. 

GPT~5.4-mini uses the fewest tool calls across all datasets ($\sim$2.1--2.3),
with little variation by task complexity. By contrast, the other three models adapt retrieval
effort to task complexity (Gemma-4 31B: 2.1 calls on FEVER, 3.8 on MMLongBench, 3.2 on Error
Detection). Despite this minimal retrieval, GPT~5.4-mini achieves the best
Macro-F1 on Error Detection (Agentic), consistent with the hypothesis that selective,
targeted evidence gathering can outperform exhaustive retrieval. On the other hand,
its lower scores on MMLongBench indicate this strategy does not generalize
across all tasks. Qwen3.6-35B-A3B has substantially higher token usage in both settings.

\subsection{Comparison to Prior Work}
\cite{zhang_detecting_2024} reported substantially higher Accuracy on the
Error Detection dataset using a RAG setting where the source abstract is
directly provided as context. In our setup, models must retrieve evidence
via Elasticsearch queries, adding retrieval as a potential failure point.
The performance gap between these configurations suggests that the source
abstract provides sufficient context for citation verification, and that supplying it directly avoids retrieval as a failure point. This is only partly corroborated by our top-$k$ ablation (\cref{tab:topk-ablation}): increasing retrieval depth from $k{=}3$ to
$k{=}5$ on Error Detection improves Macro-F1 by 5.0 points in the RAG
setting ($\Delta$F1 = +5.0 ±5.0, 95\% CI excludes 0), but performance remains far below what is reported when the
abstract is supplied directly. Distinguishing retrieval quality from
evidence interpretation would require the correct evidence to be known,
which the Error Detection dataset does not annotate.

\section{Discussion}

Our results indicate that the difficulty of citation verification is not mainly one of retrieval volume: increasing retrieval depth does not reliably improve class-balanced performance, and the models with the highest token usage are not the ones that score best. Where the remaining difficulty lies, whether in the retrieved passages, in reading them, or in the label decision, cannot be answered from our experiments. Separating these would require the correct evidence to be known, and the Error Detection dataset, which is closest to real citation verification, provides no such annotation.

The agentic setting also shows differences between models that the RAG setting does not. These are differences in how the models fail rather than in verification ability, and they require different countermeasures rather than a better prompt. Message budgets, retry policies and output constraints therefore have to be set per model.

For practical use, end-to-end reliability deserves as much attention as verification accuracy. A system that answers nine claims correctly and fails on the tenth is not equivalent to one that answers all ten slightly less accurately, especially when the output informs editorial decisions.

Overall, agentic retrieval outperforms standard RAG in the majority of the configurations we evaluate, but the advantage is neither universal nor large: it depends on the dataset and the model, and several of the individual-cell improvements we observe are within the 95\% CI of zero.
This has to be weighed against its cost:
measured per token, standard RAG is more efficient in every configuration we evaluate
(Table~\ref{tab:cost-normalised}). 
Furthermore, the additional freedom the agent is given introduces failure modes that a single retrieval pass does not have, since every tool call is another opportunity to produce an unusable output.
We hypothesize that agentic retrieval is only worth the overhead if the verification task is hard enough that a single retrieval pass is insufficient.

\section{Conclusion and Future Work}

We presented a comparative study of citation-grounded claim verification using standard RAG and agentic RAG across three datasets and four LLMs.
While all models perform strongly on FEVER, performance drops markedly on MMLongBench and Error Detection, indicating that scientific citation verification remains challenging when evidence is long, nuanced, and difficult to retrieve.

Across settings, agentic retrieval yields conditional rather than universal gains.
Gemma-4 31B improves consistently, GPT-OSS 120B and Qwen3.6-35B-A3B improve mainly on the more complex datasets, and GPT~5.4-mini degrades on FEVER and MMLongBench while improving on Error Detection.
Importantly, end-to-end quality depends not only on reasoning accuracy but also on system robustness: tool-use and formatting failures materially affect overall outcomes in the agentic setting.

Our ablation further suggests that retrieval depth alone is not the limiting factor on harder datasets, as its effect varies by dataset and setting.

Overall, agentic retrieval outperforms standard RAG in the majority of the configurations we evaluate, but the advantage is neither universal nor large. Weighted against its costs agentic retrieval is only worth the overhead when a single retrieval pass is insufficient for the verification task.

Future work should prioritize citation-aware retrieval, stricter output and tool-use constraints, and model-specific agent policies.
For stronger end-to-end evaluation, the field needs specialized datasets with fully annotated scientific papers and citation-span-level supervision. Such annotation would also make it possible to separate retrieval failure from evidence interpretation. Datasets such as SemanticCite \cite{semanticcite2025}, which annotate citations with evidence snippets across disciplines, provide a basis for the oracle-evidence experiments our current datasets do not support.

\section{Limitations}
Our study has several limitations. First, dataset availability is constrained: only one publicly available benchmark directly targets scientific citation error detection, and missing or retracted PDFs reduce comparability with prior work. Second, class imbalance in Error Detection means that high Macro-F1 can be influenced by overprediction of rare classes (especially \emph{Partially substantiate}), which may overstate practical robustness. Third, although prompts were controlled across settings, they may not be individually optimal for every dataset-model pair; targeted prompt adaptation could change absolute performance and relative model rankings.
Fourth, the generated MMLongBench claims were reviewed by a single author without a formal guideline, so no annotation agreement can be reported.
Fifth, we evaluate a single, minimal agentic architecture; agent designs developed specifically for verification may behave differently. 
Finally, we cannot isolate the contribution of retrieval quality, as this would require the correct evidence to be known and the Error Detection dataset provides no evidence annotation.

\section{Ethics and Broader Impact}
Automated citation verification carries an asymmetric risk. Wrongly
confirming an unsupported citation leaves an error in place, while wrongly
flagging a valid one raises doubt about a specific author's work. The
accuracies reported here are far below what unsupervised use would require,
and we see such systems as a way to direct human attention to citations worth
checking rather than as a replacement for it.

\section*{Acknowledgment}
This research has been partially funded by the Lamarr Institute for Machine Learning and Artificial Intelligence, which is funded by the Federal Ministry of Research, Technology and Space (BMFTR) and the state of North Rhine-Westphalia.
The authors used Claude (Anthropic) to assist with the development of data-analysis scripts and with language editing of portions of the manuscript. All AI-assisted content was reviewed and verified by the authors.

\bibliographystyle{unsrtnat}
\bibliography{bib}

\appendix
\crefalias{section}{appendix}
\crefalias{subsection}{appendix}

\section{Retrieval Depth Ablation} \label{topk_ablation}
We investigate the effect of increasing retrieval depth from $k{=}3$ to
$k{=}5$ for Gemma-4 31B on the two more complex datasets
(Table~\ref{tab:topk-ablation}). The effect depends on both dataset and
setting. 
On MMLongBench, additional context benefits the agentic setting significantly ($\Delta$F1 = +3.5 ±3.4) while RAG does not ($\Delta$F1 = +0.6 ±4.5, within the 95\% CI of zero), suggesting that the agent can selectively leverage relevant information from a larger evidence pool. On Error Detection the pattern is reversed: RAG improves significantly by +5.0 F1 (±5.0), while the agentic setting remains essentially unchanged ($\Delta$F1 $\approx$ 0, 95\% CI $\pm$8.4).
In both
datasets the agent issues fewer tool calls when each call returns more
passages (2.7 vs.\ 3.2 on Error Detection, 3.3 vs.\ 3.8 on MMLongBench),
substituting additional context for additional retrieval steps. Overall,
increasing retrieval depth yields inconsistent gains across datasets and
settings, and even the largest improvement leaves performance far below that
on FEVER.

\begin{table}[h]
\centering
\caption{Effect of retrieval depth (top-$k$) on Gemma-4 31B. Accuracy / Macro-F1 (\%). Values after $\pm$ are the half-width of the 95\% bootstrap CI for Macro-F1.}
\label{tab:topk-ablation}

\begin{tabular}{l l cc}
\toprule
& & \multicolumn{2}{c}{\textbf{Setting}} \\
\cmidrule(lr){3-4}
\textbf{Dataset} & \textbf{top-$k$} & RAG & Agentic \\
\midrule
\multirow{2}{*}{MMLongBench}     & $k=3$ & 68.7 / 67.4 $\pm$7.5          & 73.5 / 73.0 $\pm$6.9 \\
                                 & $k=5$ & 68.7 / \textbf{68.0} $\pm$7.5 & \textbf{76.5 / 76.5} $\pm$6.6 \\
\addlinespace
\multirow{2}{*}{Error Detection} & $k=3$ & 51.0 / 38.0 $\pm$6.1          & \textbf{58.2 / 44.1} $\pm$8.7 \\
                                 & $k=5$ & \textbf{54.3 / 43.0} $\pm$6.5 & 57.7 / 43.7 $\pm$8.1 \\
\bottomrule
\end{tabular}
\end{table}

\section{Reasoning Ablation for GPT 5.4-mini}\label{reasoning_ablation}

\begin{table}[h]
\centering
\caption{Effect of reasoning level on GPT 5.4-mini (Error Detection, RAG setting).
Output tokens are averaged per claim.}
\label{tab:reasoning-ablation}
\small
\begin{tabular}{l ccr}
\toprule
\textbf{Reasoning Level} & \textbf{Acc (\%)} & \textbf{Macro-F1 (\%)} & \textbf{Out tokens} \\
\midrule
None    & \textbf{53.4} & \textbf{44.6} & 79 \\
Low     & 43.8 & 32.5 & 196 \\
Medium  & 43.3 & 31.6 & 356 \\
xHigh   & 41.6 & 32.7 & 2{,}923 \\
\bottomrule
\end{tabular}
\end{table}

An ablation on reasoning levels (\cref{tab:reasoning-ablation})
reveals that increased reasoning is counterproductive for GPT~5.4-mini on
Error Detection: performance decreases from no reasoning to
xHigh reasoning. Claims in this dataset are real sentences from scientific
papers that often contain authorial additions alongside the cited content.
With higher reasoning, GPT~5.4-mini increasingly verifies the entire
sentence---including parts not attributed to the citation---against the
source, leading to systematic over-prediction of \emph{Partially
substantiate}. Other models handle this scope distinction more robustly,
suggesting that GPT~5.4-mini's reasoning disproportionately amplifies
a holistic verification strategy rather than focusing on the cited portion.
This behaviour is also expensive: average output length grows from 79 tokens
without reasoning to 2{,}923 tokens at the xHigh level, a factor of 37 for no
gain in either metric.

\section{Implementation Details}

\subsubsection{MMLongBench claim examples}

\cref{tab:data_examples} gives some examples of generated claims from the MMLongBench dataset, generated with the prompt \ref{claim_generation}.

\begin{table*}[b]
\centering
\caption{Examples of original questions and answers from the MMLongBench datasets together with the generated claims.}
\label{tab:data_examples}
\footnotesize
\begin{tabularx}{\textwidth}{>{\ttfamily\scriptsize\raggedright\arraybackslash}p{2.45cm} Y >{\raggedright\arraybackslash}p{2.5cm} Y Y}
\toprule
\textbf{Source} & \textbf{Question} & \textbf{Answer} & \textbf{Correct claim} & \textbf{Incorrect claim} \\
\midrule
2310.05634v2.pdf & From the paper, which temperature gives ChatGPT the highest alignment score? & 0.1
& According to [A], ChatGPT achieves its highest alignment score at a temperature of 0.1.
& According to [A], ChatGPT achieves its highest alignment score at a temperature of 0.7. \\
\addlinespace
2310.05634v2.pdf & According to the authors' definition of conscious incompetence, when can a sentence map to both [NA] and a list of sub-graph knowledge? & If it can be partially verified by the knowledge graph $G$
& According to the authors' definition of conscious incompetence, a sentence can map to both [NA] and a list of sub-graph knowledge when it can be partially verified by the knowledge graph $G$ [A].
& According to the authors' definition of conscious incompetence, a sentence maps to both [NA] and a list of sub-graph knowledge only when it is fully verifiable by the knowledge graph $G$ [A]. \\
2311.16502v3.pdf & Tell me all the subfields in Energy \& Power subject for this dataset. & ['Thermodynamics', 'Heat Transfer', 'Fluid Mechanics'] & The Energy \& Power subject in this dataset includes the subfields Thermodynamics, Heat Transfer, and Fluid Mechanics [A]. & The Energy \& Power subject in this dataset includes the subfield Renewable Energy Systems [A]. \\
2303.05039v2.pdf & How many items in total of Shopee related datasets in the paper? Please write the answer in int format. & Not answerable & The paper does not specify the total number of Shopee-related datasets included [A]. & The paper explicitly lists three Shopee-related datasets: Shopee-Item, Shopee-Review, and Shopee-User [A]. \\
\bottomrule
\end{tabularx}
\end{table*}

\subsection{Prompt Template}\label{prompts}
The base of the prompt instructing the task is the same for the RAG and agentic setting. Only the last part is setting-dependent. For the MMLongBench and Scientific Error Detection datasets the label explanation from the prompt template of \cite{zhang_detecting_2024} was used.

\subsubsection{Base}

\paragraph{MMLongBench and Scientific Error Detection}\leavevmode 

\begin{lstlisting}
### GOAL  
Judge the citation quality.  

### PROCESS  
Given a claim and an abstract determine if the claim is covered by the provided source. Possible labels are "Fully substantiate", "Partially substantiate" or "Unsubstantiate".  
"Fully substantiate": The reference article fully  
substantiates the relevant part of the statement  
from the present article.  
"Partially substantiate": According to the reference article, there is a minor error in the statement  
but the error does not invalidate the purpose of the  
statement.  
"Unsubstantiate": The reference part does not  
substantiate any part of the statement. This could  
be because the statement is contradictory to,  
unrelated to, or simply missing from the reference  
article.
\end{lstlisting}

\paragraph{FEVER}\leavevmode 

\begin{lstlisting}
### GOAL
Judge the citation quality.  

### PROCESS
Given a claim and an abstract determine if the claim is covered by the provided source. Possible labels are "SUPPORTS", "REFUTES" or "NOT ENOUGH INFO".  
"SUPPORTS": The reference article fully substantiates the relevant part of the statement from the present article.  
"REFUTES": The reference article contradicts the statement.
"NOT ENOUGH INFO": the statement is unrelated to, or simply missing from the reference  article.
\end{lstlisting}

\subsubsection{Agentic Instructions}\leavevmode 

\begin{lstlisting}
If the abstract does not contain enough information use the tool to search for relevant information in the document. Be as specific as possible in your search query and only use it if you think the abstract does not contain enough information to verify the claim.  
Be efficient: Use as little tool calls as possible.  
ONLY use the provided information to judge the claim, nothing else!
\end{lstlisting}

\subsubsection{RAG Instructions}\leavevmode 

\begin{lstlisting}
ONLY use the provided information to judge the claim, nothing else!  

### OUTPUT
JSON only with the keys label and reason  
\end{lstlisting}

\subsection{MMLongBench claim generation prompts} \label{claim_generation}

\begin{lstlisting}
SYSTEM PROMPT: 
You generate one correct and one incorrect claim from a question and answer pair. 
The claims should be structured as if they come from a scientific paper that is cited with the citation identifier [A]. The correct claim must be factually supported by the answer, while the incorrect claim should be plausible but not supported or contradicted by the answer. Do not use any information that is not contained in the question and answer.
Return JSON only.

USER PROMPT TEMPLATE:
Question: {question}
Answer: {answer}

Generate:
1) one factually correct claim supported by the answer
2) one plausible but factually incorrect claim contradicted by or unsupported by the answer

Return ONLY a JSON object with keys:
- correct_claim
- wrong_claim
\end{lstlisting}

\section{Agent}\label{agent}
We used Pydantic AI agents for the implementation with the `exhaustive' end strategy, 3 retries for tool calls and output validation and a maximum of 50 messages per agent run.

\end{document}